\documentclass[conference]{IEEEtran}
\usepackage{amsmath,amssymb}
\IEEEoverridecommandlockouts
\usepackage{graphicx}
\usepackage{booktabs}
\usepackage{multirow}
\usepackage{xcolor}
\usepackage{cite}

\renewcommand{\footnoterule}{%
    \kern -3pt
    \hrule width 0.4\columnwidth height 0.4pt
    \kern 2.6pt
}

\begin{document}

\title{Meditation Induced Modulation of Functional Connectivity}

\author{\IEEEauthorblockN{Gul Efsan Ozbekoglu, Angqi Li, Saiprasad Ravishankar, Selin Aviyente}
\IEEEauthorblockA{Michigan State University, East Lansing, MI, USA}

\thanks{\copyright~2026 IEEE. Personal use of this material
is permitted. Permission from IEEE must be obtained for
all other uses, in any current or future media, including
reprinting/republishing this material for advertising or
promotional purposes, creating new collective works,
for resale or redistribution to servers or lists, or
reuse of any copyrighted component of this work in
other works.}

}

\maketitle

\begin{abstract}
Focused attention meditation (FAM) is both a sustained cognitive task and a therapeutic tool, yet how training changes large-scale brain coordination is not well understood. We study how six weeks of Japa meditation training with two different mantras, the Hare Krishna (HK) mantra and the shorter Sa-Ta-Na-Ma (SA) mantra, changes alpha-band functional connectivity in novice meditators. Phase synchrony between 12 frontoparietal EEG channels is estimated with a reduced interference Rihaczek time-frequency distribution, and the change in phase locking value (PLV) during silent meditation from before to after training is compared between groups in the lower (8--10 Hz) and upper (10--12 Hz) alpha bands. The two groups change in opposite directions: frontoparietal synchrony increases after HK training and decreases after SA training. Edge-wise tests show more group differences in the upper alpha band, with the strongest effect on the CP3--CPz connection. While classifiers trained on session-averaged PLV changes perform poorly, classifiers using window-level PLV changes reach up to 78.2\% accuracy and an area under the curve of 0.87, indicating that the time-varying structure of connectivity carries information lost by averaging.
\end{abstract}


\section{Introduction}

Focused attention meditation (FAM) asks the practitioner to hold attention on a single object and return to it when the mind wanders \cite{Lutz2008}. It is studied both as a controlled, continuous cognitive task and as a clinical intervention, and has been linked to psychological and physiological changes such as improved markers of autonomic regulation. Even short-term training improves attention and self-regulation \cite{Tang2007}. Japa meditation is a form of FAM built on the repetition of a mantra, spoken aloud, softly, or as inner speech. The two mantras investigated in this study differ in their structural and linguistic characteristics: Sa-Ta-Na-Ma (SA) consists of a short sequence of four syllables, whereas the Hare Krishna (HK) mantra comprises a longer rhythmic sequence of 16 words formed by the repetition of three distinct words (Hare, Krishna, and Rama) \cite{oman2025mantra,acharya2025autonomic}. Although both practices fall within the same category of FAM, such structural and linguistic differences may impose distinct attentional and cognitive demands. Whether these differences lead to distinct neural adaptations following meditation training remains poorly understood.

Electroencephalography (EEG) provides a means of tracking continuous cognitive states such as sustained attention, fatigue, and mind-wandering, with distinct neural signatures observed during FAM and mind-wandering \cite{Brandmeyer2018}. Among different EEG frequency bands, alpha-band oscillations (8--12 Hz) have received considerable attention in meditation research \cite{Lomas2015,rodriguez2024assessing,rodriguez2021eeg}. Their relevance to FAM is supported by their proposed role in regulating cortical excitability and selectively gating information processing in support of attention \cite{Klimesch2012}. Our previous spectral analysis of the same longitudinal EEG dataset revealed divergent alpha oscillatory adaptations following HK and SA training \cite{li2026not,li2026fame}. Specifically, SA training was associated with a decrease in alpha frequency, whereas HK training exhibited a different pattern of alpha frequency modulation. These divergent patterns may reflect differences in attentional engagement and cognitive demands between the two mantra-based practices. These findings raise the question of whether such divergent oscillatory adaptations are reflected not only in the spectral characteristics of individual EEG channels but also in their functional connectivity.

Functional connectivity characterizes statistical dependencies between spatially distributed neural signals, providing complementary information to conventional spectral analysis. 
Given the involvement of frontoparietal networks in sustained attention and executive control, functional connectivity among frontal and parietal EEG channels is of particular interest in the study of FAM \cite{hasenkamp2012mind}. Previous studies have reported higher anterior-posterior alpha coherence during Transcendental Meditation compared with eyes-closed rest \cite{Travis1999}, as well as associations between phase synchrony during FAM and attentional performance following meditation training \cite{yoshida2020focused}. While these studies highlight the relevance of phase synchronization to meditation and attentional regulation, it remains unclear whether different mantra-based practices within FAM are associated with distinct longitudinal changes in functional connectivity. Given the divergent alpha frequency adaptations observed in our previous study and the evidence linking lower and upper alpha oscillations to partially distinct cognitive processes \cite{klimesch1999eeg}, it is also of interest to investigate whether these connectivity changes exhibit frequency-specific characteristics within the alpha band.


Building upon our previous spectral findings, this study extends the investigation of mantra-specific neural adaptations to functional connectivity using longitudinal EEG recordings from 31 participants who completed six weeks of HK or SA meditation training. We characterize training-related changes in frontoparietal phase synchrony within the lower (8--10 Hz) and upper (10--12 Hz) alpha bands. Our analysis consists of two complementary components: (i) statistical comparisons of connectivity changes between the two mantra groups to characterize their longitudinal adaptations, and (ii) subject-independent classification using session-averaged and window-level PLV features to evaluate the discriminative information retained at different temporal aggregation scales.

\section{Background: Time-Frequency Phase Synchrony}
Functional connectivity is defined as the statistical dependency between distinct brain regions 
and is the key to understanding how the coordinated and integrated activity in the human brain takes place \cite{chiarion2023connectivity}. Different functional connectivity measures have been proposed to quantify the statistical dependency from rhythmic EEG/MEG activity including linear (e.g. correlation and coherence) and nonlinear (e.g. mutual information and generalized synchronization and phase synchrony) metrics \cite{david2004evaluation,pereda2005nonlinear}. Among many plausible mechanisms for neuronal interaction, transient formation of synchronous neural ensembles, i.e., oscillating neural ensembles with covarying phase, at both local and large scales, are of particular interest. 

Phase synchrony quantifies the relation between the temporal structures of the signals regardless of signal amplitude \cite{rosenblum1996phase}. Synchronization of two periodic nonindentical oscillators is understood as adjustment of their rhythms, or appearance of phase locking which is defined as $|n\phi_x(t)-m\phi_y(t)|\mod 2\pi\le \text{const}$ where $n$ and $m$ are some integers ($n=m$ for within frequency synchronization, $n\neq m$ for cross-frequency synchronization). Two steps are needed to quantify phase synchrony: 1) estimate the instantaneous phase of each signal at a given frequency and 2) quantify the degree of phase synchronization using statistical measures.

Different methods for estimating the instantaneous phase of the signals have been proposed in the literature including the Hilbert transform \cite{rosenblum1996phase}, Continuous Wavelet Transform (CWT) \cite{Lachaux1999} and Empirical Mode Decomposition (EMD) \cite{sweeney2007novel}. Existing methods suffer from the assumption of narrowband signals, e.g., Hilbert transform, and non-uniform time-frequency resolution, e.g., CWT. 

In order to address these limitations, we introduced a time-varying phase estimation method based on Cohen's class of distributions \cite{cohen1989time}. In particular, we use the complex-valued RID-Rihaczek distribution of a signal $x(t)$ \cite{Aviyente2011}:
\begin{equation}
C_x(t,\omega)=\iint e^{-\frac{(\theta\tau)^2}{\sigma}}\,e^{j\frac{\theta\tau}{2}}\,A_x(\theta,\tau)\,e^{-j(\theta t+\omega\tau)}\,d\tau\, d\theta,
\end{equation}
where $A_x(\theta,\tau)=\int x(u+\frac{\tau}{2})x^*(u-\frac{\tau}{2})e^{j\theta u}du$ is the ambiguity function of the signal.  $e^{-\frac{(\theta\tau)^2}{\sigma}}$ is the kernel function corresponding to Choi-Williams distribution and  $e^{j\frac{\theta\tau}{2}}$ is the kernel function for Rihaczek distribution. This formulation multiplies the kernel of the Rihaczek distribution with the kernel of a reduced interference distribution, i.e., Choi-Williams distribution, in the ambiguity domain to reduce the effect of  cross-terms. This distribution still satisfies the marginals and preserves the energy, and is a complex energy distribution at the same time. The time-varying phase estimate from the RID-Rihaczek distribution can be obtained as $\phi_{x}(t,\omega)=\textrm{arg}\left[\frac{C_{x}(t,\omega)}{|C_{x}(t,\omega)|}\right]$. 

For two channels $i$ and $j$, the time and frequency dependent phase difference can be  computed as
\begin{equation}
\Phi_{ij}(t,\omega)=\textrm{arg}\left[\frac{C_{i}(t,\omega)C_{j}^{*}(t,\omega)}{|C_{i}(t,\omega)C_{j}(t,\omega)|}\right],
\end{equation}
and the single-trial phase locking value (PLV) over a window of $\delta$ samples is given by
\begin{equation}
\mathrm{PLV}_{ij}(t,\omega)=\Big|\frac{1}{\delta}\int_{t-\delta/2}^{t+\delta/2}\exp[j\Phi_{ij}(u,\omega)]du\Big|.
\end{equation}
This measure is always between 0 and 1. In our analysis, we concentrated on the mean PLV within a time window of interest and frequency band. Thus, the time-averaged and
 band-limited PLV is given as  $\mathrm{PLV}_{ij}=\frac{1}{|B||T|}\int_{\omega\in B}\int_{t\in T}\mathrm{PLV}_{ij}(t,\omega)dt\,d\omega$. 
\section{Methods}

\subsection{Participants and Protocol}
A total of 74 healthy college students (mean age: 22 years; 46 females, 28 males) were
recruited from Michigan State University to participate in the study \cite{li2026fame}. Participants were trained in specific techniques categorized under FAM. These
variants included focusing on sensations created by breathing, referred to as Breath Focus, and
Japa (mantra-based meditation), which utilized the mantras SA-TA-NA-MA (SA group) and Hare Krishna (HK group). After a baseline session that included a guided demonstration with a meditation coach, participants practiced daily for six weeks (5 mins/day in week 1, 10 mins/day in week 2, 15 mins/day in weeks 3--6), kept a daily adherence journal, and met with the coach at mid-intervention. EEG was recorded before (PRE) and after (POST) training with the same task sequence: 2 mins eyes-open rest, 4 mins eyes-closed rest, 8 mins active (vocalized or with alternating nostril breathing) meditation, 4 mins eyes-closed rest, and 8 mins silent meditation. 
Silent meditation involved repeating the mantra inside the head or simply noticing the breath.

In this study, we  targeted the less studied Japa meditation methods and focused on
31 participants who completed both the pre- and post-training meditation sessions. This included 16 and 15 participants in the HK and SA groups, respectively. The analysis focused on the difference in functional connectivity between pre- and post-training silent meditation sessions for the middle 4 minutes. 

\subsection{EEG Processing}
EEG was sampled at 250 Hz and preprocessed  focusing
on automated artifact suppression and signal retention. This included zero-phase high-pass filtering, Zapline-plus line-noise removal, and Artifact Subspace Reconstruction (ASR) \cite{li2026fame}. Neural
activity was isolated via Independent Component Analysis (ICA) with ICLabel classification.  We focused our analysis on a 12-channel frontoparietal subnetwork: six frontal and frontocentral channels (F3, Fz, F4, FC3, FCz, FC4) and six centroparietal and parietal channels (CP3, CPz, CP4, P3, Pz, P4). For PLV computation, signals were divided into 5~s windows  with a 2.5~s overlap. For each window, the RID-Rihaczek distribution was computed and PLV was derived for all 66 channel pairs in the lower (8--10 Hz) and upper (10--12 Hz) alpha bands. The change in PLV after training for subject $s$, edge $(i,j)$ and frequency band $B$, i.e., lower or upper alpha band, is computed as:
\begin{equation}
\Delta\mathrm{PLV}_{s,ij}^{(B)}=\mathrm{PLV}_{s,ij,\mathrm{POST}}^{(B)}-\mathrm{PLV}_{s,ij,\mathrm{PRE}}^{(B)}.
\end{equation}

The subsequent analysis is based on two feature representations: (i) session-averaged features, obtained by averaging PLV across all windows within each meditation session and computing the POST--PRE difference, yielding a 66-dimensional $\Delta$PLV feature vector for each subject within each alpha sub-band; and (ii) window-level features, obtained by computing PLV differences between temporally matched POST and PRE windows, yielding 2{,}945 66-dimensional feature vectors across all subjects within each alpha sub-band.

\subsection{Statistical Analysis}
For each edge and band, the session-averaged $\Delta\mathrm{PLV}_{s,ij}^{(B)}$ values of the HK and SA groups were compared with a two-sided nonparametric Wilcoxon rank-sum test. Multiple comparisons over the 66 edges were controlled separately for each band with the Benjamini-Hochberg false discovery rate (FDR) \cite{Benjamini1995} and with Bonferroni correction ($\alpha=0.05/66$).

\subsection{Classification}
We trained five classifiers to predict group membership (HK vs.\ SA) using the extracted features: linear SVM, RBF-kernel SVM, $k$-nearest neighbors ($k$-NN), elastic-net logistic regression, and a multilayer perceptron (MLP). Features were standardized with statistics from the training fold only. For session-averaged features, performance was estimated with leave-one-subject-out cross-validation, with hyperparameters  tuned by an inner stratified 5-fold cross-validation.

For the window-level classification, we used stratified five-fold cross-validation for linear SVM, RBF-SVM, elastic-net logistic regression, and MLP, with 80\% of the samples used for training and 20\% for testing in each fold. For $k$-NN, we used leave-one-window-out cross-validation. Pre-defined hyperparameter configurations were employed without nested cross-validation. Accuracy and area under the ROC curve (AUC) were computed from pooled out-of-fold predictions.

\section{Results}

\subsection{Group Differences in Connectivity Change}
\begin{figure*}[t]
\centering
\includegraphics[width=0.85\textwidth]{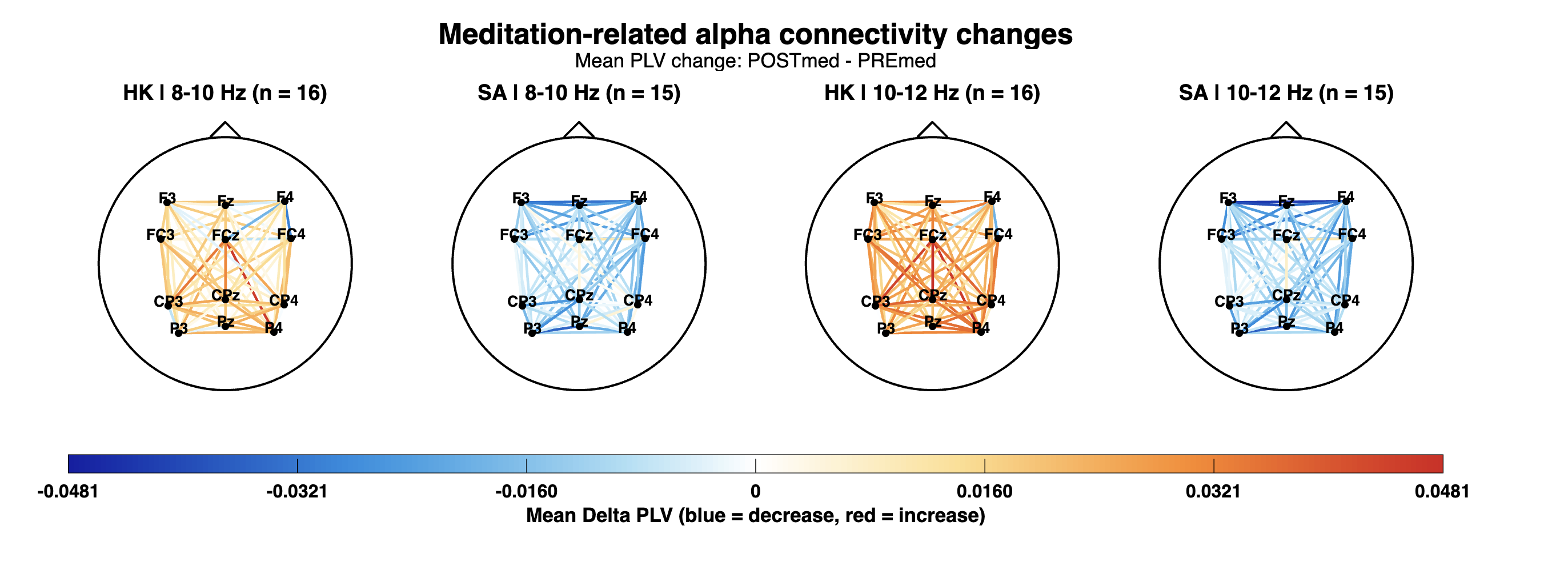}
\caption{Group-mean change in alpha-band PLV (POST $-$ PRE) during silent meditation for HK ($n=16$) and SA ($n=15$) in the lower (left) and upper (right) alpha bands. Red: increase; Blue: decrease.}

\label{fig:topo}
\end{figure*}

Fig.~\ref{fig:topo} shows the group-level mean change in alpha-band PLV from before to after training (POST $-$ PRE meditation) for each of the 66 frontoparietal connections. The two mantras produce changes in opposite directions. After HK training, synchrony increased across most of the network, while after SA training it mostly decreased. HK showed a higher mean $\Delta$PLV than SA for both the lower and upper alpha bands, with the separation being stronger and more widespread, especially among centroparietal and parietal sites (CP3, CPz, P3, Pz, P4) and along the midline from FCz to the parietal channels. The SA decreases are concentrated on frontal connections (F3--Fz--F4) and on connections from left parietal sites. In the lower alpha band, changes in PLV for the Hare Krishna mantra are weaker and include a few small decreases at right frontal sites (F4, FC4). The effects are small, with group means of at most about 0.05, and the distributions of the two groups overlap considerably. No individual connection differed significantly between groups after Benjamini-Hochberg FDR correction (all $q>0.05$).  
Together, these results suggest that the two mantras lead to different reorganizations of frontoparietal alpha synchrony. HK may increase frontoparietal coordination, while SA reduces it, especially among frontal regions.

\begin{figure*}[t]
\centering
\includegraphics[width=0.7\textwidth]{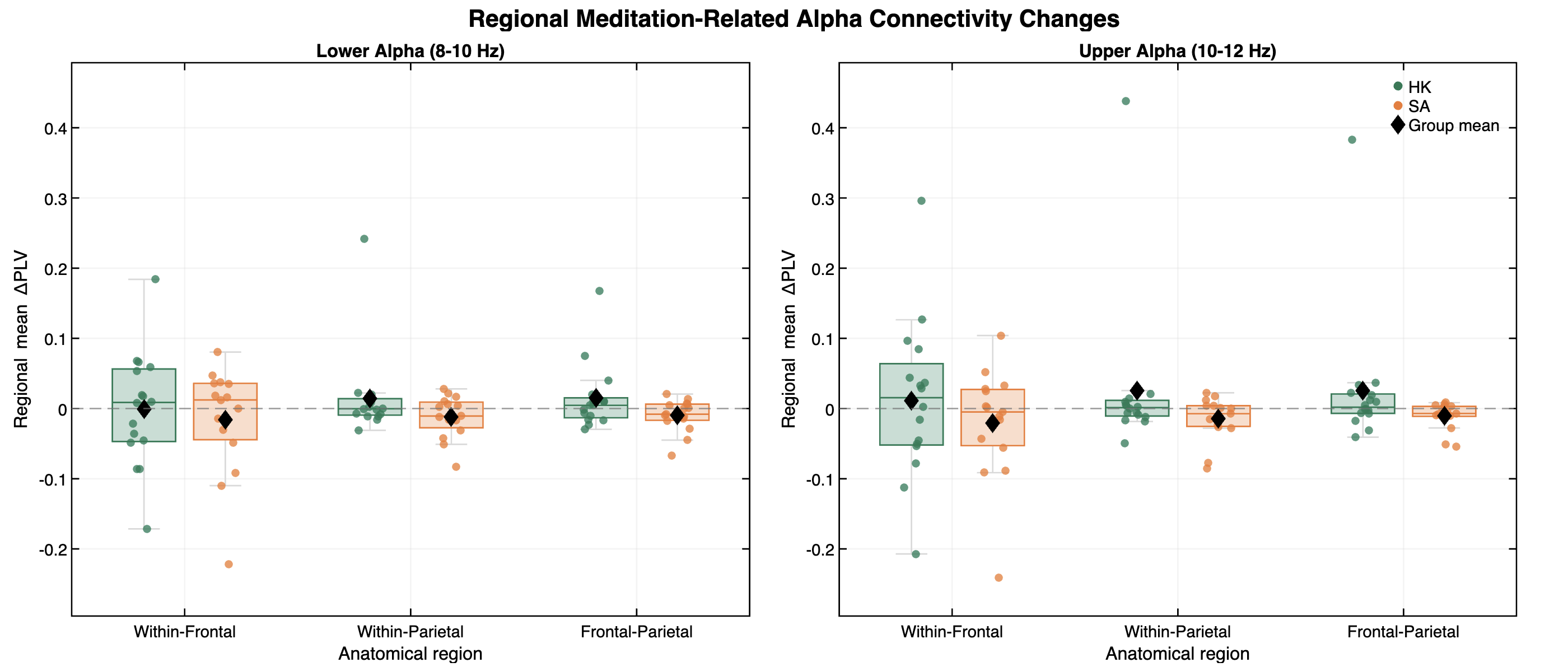}
\caption{Regional change in alpha-band PLV (POST $-$ PRE meditation) in the lower (8--10 Hz, left) and upper (10--12 Hz, right) alpha bands. Each dot is one participant's mean $\Delta$PLV over the connections within the frontal channels, within the parietal channels, or between the two. Boxes show the median and interquartile range, and diamonds show group means. HK: $n=16$; SA: $n=15$.
}
\label{fig:regional}
\end{figure*}

To see whether these changes are specific to certain regions, we averaged each participant's $\Delta$PLV over three groups of connections: connections among the frontal channels (F3, Fz, F4, FC3, FCz, FC4), connections among the parietal channels (CP3, CPz, CP4, P3, Pz, P4), and connections between the frontal and parietal channels (Fig.~\ref{fig:regional}). The SA group mean was negative in all three regions and both bands. The HK group mean was positive in every case except within-frontal connections in the lower band, where it was near zero. As in Fig.~\ref{fig:topo}, the groups separate more clearly in the upper alpha band, especially for frontal-parietal connections, where most HK participants lie above zero and most SA participants lie below it. Within-frontal connections varied the most across participants in both groups and bands, while the parietal and frontal-parietal changes clustered tightly around zero. The group differences are small compared with this individual variability, and the two distributions overlap substantially in every region. This explains why the consistent direction of change across connections does not produce significant differences at the level of individual connections.

Table~\ref{tab:wilcoxon} summarizes the edge-wise group comparisons. No edge differed significantly between HK and SA after FDR correction in either band (all $q\ge0.41$). Six edges reached uncorrected $p<0.05$: two in the lower alpha band and four in the upper band. In every case, the median $\Delta$PLV was positive or near zero for HK and negative for SA, with moderate to large effect sizes ($r_{rb}=0.43$--$0.54$). Two connections appeared in both bands: CP3--CPz, within the left centroparietal region, and FC4--CP4, linking right frontocentral and centroparietal sites. The remaining edges also connected frontal or frontocentral sites to parietal sites. Although no single edge stands out after correction, the direction of the effect is highly consistent across the network. The rank-biserial correlation was positive, meaning HK $>$ SA, for 59 of 66 edges in the lower band and 60 of 66 in the upper band, and for 35 of 36 frontal-parietal edges in both bands. Effect sizes were also larger for frontal-parietal edges (mean $r_{rb}=0.20$ and $0.24$) than for edges within the frontal region ($0.07$ and $0.14$). When $\Delta$PLV was averaged over all 66 edges, the group difference was not significant ($p=0.46$ and $p=0.19$ for the low and high alpha frequency bands, respectively), 
though it was larger in the upper band ($r_{rb}=0.28$ vs.\ $0.16$). Taken together, these results point to a weak but spatially consistent divergence between the two practices. It is concentrated on frontoparietal connections and is more pronounced in the upper alpha band.
\begin{table}[t]
\centering
\caption{HK vs.\ SA differences in alpha-band $\Delta$PLV (Wilcoxon rank-sum): edges with uncorrected $p<0.05$ and the whole-network average}
\label{tab:wilcoxon}
\setlength{\tabcolsep}{3.5pt}
\begin{tabular}{llcccccc}
\toprule
 & & & \multicolumn{2}{c}{Median $\Delta$PLV} & & & \\
\cmidrule(lr){4-5}
Band & Edge & Region & HK & SA & $r_{rb}$ & $p$ & $q$ \\
\midrule
\multirow{2}{*}{8--10 Hz}
 & CP3--CPz & P   & 0.015 & $-0.022$ & 0.54 & 0.011 & 0.45 \\
 & FC4--CP4 & F-P & 0.002 & $-0.021$ & 0.53 & 0.013 & 0.45 \\
\midrule
\multirow{4}{*}{10--12 Hz}
 & FC4--CP4 & F-P & 0.001 & $-0.019$ & 0.51 & 0.017 & 0.41 \\
 & FC4--P3  & F-P & 0.017 & $-0.021$ & 0.50 & 0.019 & 0.41 \\
 & CP3--CPz & P   & 0.016 & $-0.025$ & 0.50 & 0.019 & 0.41 \\
 & F3--Pz   & F-P & 0.008 & $-0.020$ & 0.43 & 0.042 & 0.63 \\
\midrule
8--10 Hz  & All 66 & -- & $-0.003$ & $-0.006$ & 0.16 & 0.46 & 0.46 \\
10--12 Hz & All 66 & -- & 0.003 & $-0.003$ & 0.28 & 0.19 & 0.37 \\
\bottomrule
\end{tabular}\\[3pt]
\parbox{0.95\columnwidth}{\footnotesize HK: $n=16$; SA: $n=15$. Region: P, within parietal; F-P, frontal-parietal. $r_{rb}$: rank-biserial correlation, positive when HK $>$ SA. $q$: Benjamini-Hochberg FDR over the 66 edges in each band. ``All 66'': each participant's $\Delta$PLV averaged over all edges.}
\end{table}


\subsection{Classification}
Table~\ref{tab:clf_subject} reports classification results for time-averaged PLV measures. With session-averaged features, accuracy is low. For most classifiers, accuracy is low for the lower alpha band with the highest accuracy achieved for $k$-NN for the upper alpha frequency band.
\begin{table}[t]
\centering
\caption{HK vs.\ SA classification using session-averaged $\Delta$PLV features (leave-one-subject-out, $N=31$)}
\label{tab:clf_subject}
\setlength{\tabcolsep}{5pt}
\begin{tabular}{lcccc}
\toprule
 & \multicolumn{2}{c}{8--10 Hz} & \multicolumn{2}{c}{10--12 Hz} \\
\cmidrule(lr){2-3}\cmidrule(lr){4-5}
Classifier & Acc. (\%) & AUC & Acc. (\%) & AUC \\
\midrule
Linear SVM     & 45.2 & \textbf{0.533} & 38.7 & 0.433 \\
RBF-SVM        & 19.4 & 0.242 & 32.3 & 0.342 \\
$k$-NN$^{\ast}$ & 41.9 & 0.421 & \textbf{54.8} & \textbf{0.533} \\
Elastic net    & 38.7 & 0.354 & 35.5 & 0.113 \\
MLP            & \textbf{51.6} & 0.475 & 51.6 & 0.533 \\
\bottomrule
\end{tabular}\\[3pt]
\parbox{0.9\columnwidth}{\footnotesize $^{\ast}$Most frequently selected $k$: 1 (8--10 Hz), 5 (10--12 Hz). Features: POST $-$ PRE meditation PLV over 66 edges, RID-Rihaczek with 256 frequency bins. Hyperparameters tuned by inner stratified 5-fold CV; positive class: HK.}
\end{table}

\begin{table}[t]
\centering
\caption{HK vs.\ SA classification using window-level $\Delta$PLV features (stratified 5-fold CV, 2{,}945 windows from 31 participants)}
\label{tab:clf_window}
\setlength{\tabcolsep}{5pt}
\begin{tabular}{lcccc}
\toprule
 & \multicolumn{2}{c}{8--10 Hz} & \multicolumn{2}{c}{10--12 Hz} \\
\cmidrule(lr){2-3}\cmidrule(lr){4-5}
Classifier & Acc. (\%) & AUC & Acc. (\%) & AUC \\
\midrule
Linear SVM  & 67.8 & 0.735 & 69.4 & 0.762 \\
RBF-SVM     & \textbf{77.0} & \textbf{0.852} & \textbf{78.2} & \textbf{0.866} \\
$k$-NN      & 71.5 & 0.768 & 72.3 & 0.787 \\
Elastic net & 67.3 & 0.738 & 69.5 & 0.760 \\
MLP         & 70.8 & 0.775 & 72.4 & 0.795 \\
\bottomrule
\end{tabular}
\end{table}
Classification accuracy increases for all classifiers with window-level features as shown in Table \ref{tab:clf_window}. All five classifiers improve, and all perform better in the upper band than in the lower band. The RBF-SVM achieves the best result, 78.2\% accuracy and 0.866 AUC in the upper band. These results indicate that averaged connectivity may be removing the dynamics of the differences between mantra types. Furthermore, upper-alpha band is more informative for discriminating between the two mantra types consistent with prior work \cite{li2026not} and the statistical findings presented above.

\section{Conclusions}

In this paper, we studied the modulation of functional connectivity  after six weeks of meditation training. In particular, we show how two different mantras  produce opposite changes in alpha-band frontoparietal synchrony. HK training increased frontoparietal coupling, while SA training reduced frontal and frontoparietal coupling. This agrees with the spectral findings on the same cohort, where HK raised and SA slowed the alpha frequency \cite{li2026not}, and is consistent with HK acting as a higher-load, more engaging practice and SA as a more relaxing one. Using the PLV differences as features, we also presented classification results where session-averaged features showed lower discriminability between the two mantra types compared to temporal features. This is likely due to the large individual variability and the loss of temporal information when connectivity is averaged over a session. The gain from window-level features, together with the upper band becoming the more informative one, indicates that the dynamics of connectivity, rather than its mean, distinguish the two practices. The main limitation of the current study is  the small sample size.  Future work will model the time-varying connectivity directly, for example by identifying recurring network states and their switching rates, extend the analysis to whole-head networks and other frequency bands. 
\bibliographystyle{IEEEtran}
\bibliography{refs}

\end{document}